\documentclass[aps,pra,reprint,superscriptaddress,longbibliography,nobibnotes]{revtex4-2}
\usepackage{amsmath,amssymb,bm,mathtools}
\usepackage{graphicx}
\usepackage{hyperref}
\usepackage{xcolor}
\usepackage{array}
\hypersetup{colorlinks=true,citecolor=blue,linkcolor=blue,urlcolor=blue}
\newcommand{\Res}{\operatorname{Res}}
\newcommand{\BIC}{\mathrm{BIC}}
\newcommand{\e}{\mathrm{e}}
\newcommand{\ii}{\mathrm{i}}

\begin{document}

\title{Spectral mechanisms of charging in a two-giant-atom waveguide quantum battery}

\author{Xin-Yuan Yang}
\affiliation{Key Laboratory of Opto-electronic Control and Detection Technology of University of Hunan Province, and College of Physics and Electronic Engineering, Hengyang Normal University, Hengyang 421002, China}
\author{Yan Liu}
\affiliation{Key Laboratory of Opto-electronic Control and Detection Technology of University of Hunan Province, and College of Physics and Electronic Engineering, Hengyang Normal University, Hengyang 421002, China}
\author{Wangjun Lu}
\affiliation{Institute of Engineering Education and Engineering Culture Innovation and Department of Maths and Physics, Hunan Institute of Engineering, Xiangtan 411104, China}
\author{Qing-Ao Xiang}
\affiliation{Key Laboratory of Opto-electronic Control and Detection Technology of University of Hunan Province, and College of Physics and Electronic Engineering, Hengyang Normal University, Hengyang 421002, China}
\author{Ya-Ju Song}
\email{yjsong@hynu.edu.cn}
\affiliation{Key Laboratory of Opto-electronic Control and Detection Technology of University of Hunan Province, and College of Physics and Electronic Engineering, Hengyang Normal University, Hengyang 421002, China}
\affiliation{Key Laboratory of Low Dimensional Quantum Structures and Quantum Control of Ministry of Education, Hunan Normal University, Changsha 410081, China}

\begin{abstract}
We investigate charging in a quantum battery of two giant atoms coupled to a finite-band coupled-resonator waveguide (CRW) in the single-excitation regime. Projecting the resolvent onto the atomic subspace decomposes the charger-to-battery transfer amplitude into bound-state poles, resonance poles, and a branch-cut contribution. The off-diagonal residues quantify each pole's contribution to excitation transfer, while pole energies and linewidths determine coherent oscillations and radiative decay. At weak coupling and bare resonance, the compact braided geometry supports two narrow resonances on either side of the band-center radiation zero, rather than exact bound states in the continuum (BICs). Their splitting scales as $\Delta E\propto g^2/J$, while their radiative linewidth scales as $\Gamma\propto g^6/J^5$, with $g$ the atom-resonator contact coupling and $J$ the CRW hopping amplitude. Thus, $\Gamma/\Delta E\propto(g/J)^4$; together with their large, nearly opposite transfer residues, this enables nearly complete excitation transfer before appreciable radiative decay. In the lossless-waveguide limit, bound states govern the long-time dynamics, with interference between distinct bound energies sustaining population oscillations. At strong coupling, the coherent sum of four BOC contributions reproduces the post-transient charging dynamics for small coupling-point separations. We further show that, in the dispersive regime, increasing the common detuning can enhance the peak battery population at weak coupling while delaying its occurrence. These results establish a unified spectral description of transient and persistent excitation transfer in waveguide-mediated quantum batteries.
\end{abstract}

\maketitle

\section{Introduction}

Quantum batteries have attracted considerable interest as quantum devices for energy storage and extraction, with potential applications in quantum technologies \cite{Binder2015,Campaioli2024}. Their performance is commonly characterized by the stored energy, charging time, and extractable work, which depend on the interactions between the battery and its charging system \cite{Campaioli2017,Caravelli2021}. In waveguide-mediated quantum batteries, the waveguide mediates coherent excitation exchange between the charger and the battery while simultaneously opening radiative channels \cite{Song2024}. The competition between energy transfer and radiation therefore plays a key role in determining the charging dynamics. Moreover, excitation retained in the composite charger-battery-waveguide system does not necessarily correspond to energy stored in the battery. Understanding which spectral components contribute to the actual charger-to-battery transfer is therefore essential for characterizing the charging process and its long-time behavior.

Waveguide quantum electrodynamics (QED) provides a versatile platform for engineering light-matter interactions through spatially structured couplings \cite{Roy2017,Sheremet2023,GonzalezTudela2024}. A giant atom couples to a waveguide at multiple spatially separated points, where propagation phases generate interference that modifies radiative decay and coherent interactions \cite{Gustafsson2014,Kockum2014}. For multiple giant atoms, different arrangements of the coupling points further control collective radiation and waveguide-mediated interactions \cite{Kockum2018,Soro2023}. These effects have also been explored in photon scattering \cite{SongQiao2020,CaiJia2021,LiuSong2026} and non-Markovian dynamics \cite{Guo2017,Andersson2019}. A coupled-resonator waveguide (CRW) introduces a finite photonic band \cite{Zhou2008}, allowing localized states to coexist with propagating modes \cite{QiaoSong2019,Zhang2023CRW,JiaYu2024}. The interplay between spatial interference and finite-band dispersion can therefore reshape the spectrum and support localized states both within and outside the propagating band.

Among the localized states supported by structured waveguides, bound states in the continuum (BICs) and bound states outside the continuum (BOCs) are of particular interest. BICs are localized eigenstates embedded in the propagating spectrum \cite{Friedrich1985,Hsu2016,GuoBIC2020}, whereas BOCs lie outside the photonic band and possess evanescent photonic components \cite{JohnWang1990,ZhaoWang2020,Calajo2016}. Their formation and dynamics have been investigated in giant-atom systems, including photon localization, photon-mediated interactions, and persistent excitation oscillations \cite{Wang2021,Xiao2022,Wang2024,GuoOscillating2020,Yu2025BIC,Lu2026OBS,WuAn2026}. Bound-state interactions have also been studied in superconducting circuits \cite{Sundaresan2019}, while BICs have been explored for quantum entanglement and state transfer \cite{Legon2026,GuoArray2026}. More recently, giant-atom architectures have been extended to quantum batteries, where coupling geometry and spatial interference provide means of controlling radiative losses and charging dynamics \cite{Yan2026,QiaoZhao2026}.

These developments motivate a closer examination of how the dressed-state spectrum determines the actual energy transferred to a quantum battery. In particular, a long-lived charging response may arise from either a narrow resonance with a finite linewidth or an exact bound state. Although these contributions can produce similar dynamics over finite observation times, their long-time behavior is fundamentally different. Moreover, a zero of the radiation amplitude alone does not guarantee an exact BIC; the dressed eigenvalue condition must also be satisfied. The contribution of a dressed mode to battery charging is likewise not determined by its atomic weight alone. For an initially excited charger and a battery in its ground state, the relevant quantity is the off-diagonal spectral amplitude connecting these two states. Distinguishing the existence, lifetime, and transfer capability of dressed modes is therefore essential for understanding the underlying charging mechanisms.

In this work, we investigate a quantum battery formed by two giant atoms coupled to a finite-band CRW. By analyzing the poles and off-diagonal residues of the projected atomic Green function, we connect the dressed-state spectrum to charger-to-battery transfer. We consider separated, braided, and nested coupling geometries and examine the distinct roles of resonances and exact bound states in charging dynamics. At weak coupling and bare resonance, the compact braided geometry exhibits a dressed doublet shifted from the band-center radiation zero. The associated poles are narrow resonances rather than exact BICs. Their finite linewidths and large, nearly opposite off-diagonal residues account for substantial transient charging before appreciable radiative decay. We further show that the off-diagonal residues of exact BICs and BOCs determine their contributions to persistent dynamics: a single contributing bound-state energy yields a stationary population component, whereas distinct bound-state energies generate persistent beats in the ideal lossless infinite-waveguide limit. At strong coupling, the coherent superposition of four BOC amplitudes reproduces the post-transient dynamics over the time interval examined. We also derive geometry-dependent band-edge thresholds for BOC formation and show that, in the dispersive regime considered, increasing common detuning enhances the finite-window peak population while delaying its occurrence. Together, these results clarify how the dressed-state spectrum and its off-diagonal residues govern transient and persistent charging in the single-excitation regime.

The remainder of this paper is organized as follows. Section~\ref{sec:model} introduces the model, Green-function representation, and battery observables. Section~\ref{sec:spectrum} derives the BIC conditions, resonance linewidths, and geometry-dependent BOC thresholds. Section~\ref{sec:charge} examines the weak- and strong-coupling charging dynamics and the effects of detuning. Section~\ref{sec:implementation} examines the effects of parameter mismatches and dissipation and discusses experimental feasibility. Section~\ref{sec:Conclusions} summarizes the main results.

\section{System Model and Green function formalism}
\label{sec:model}

In this section, we introduce the two-giant-atom CRW
battery in the single-excitation sector and construct
the projected atomic Green function. We then derive
the charger-to-battery transfer amplitude from its
poles, residues, and branch-cut contribution. Finally,
we define the battery population and ergotropy to
characterize the charging dynamics.

\subsection{Two-giant-atom quantum battery}
\begin{figure}[t]
\centering
\includegraphics[width=0.9\linewidth]{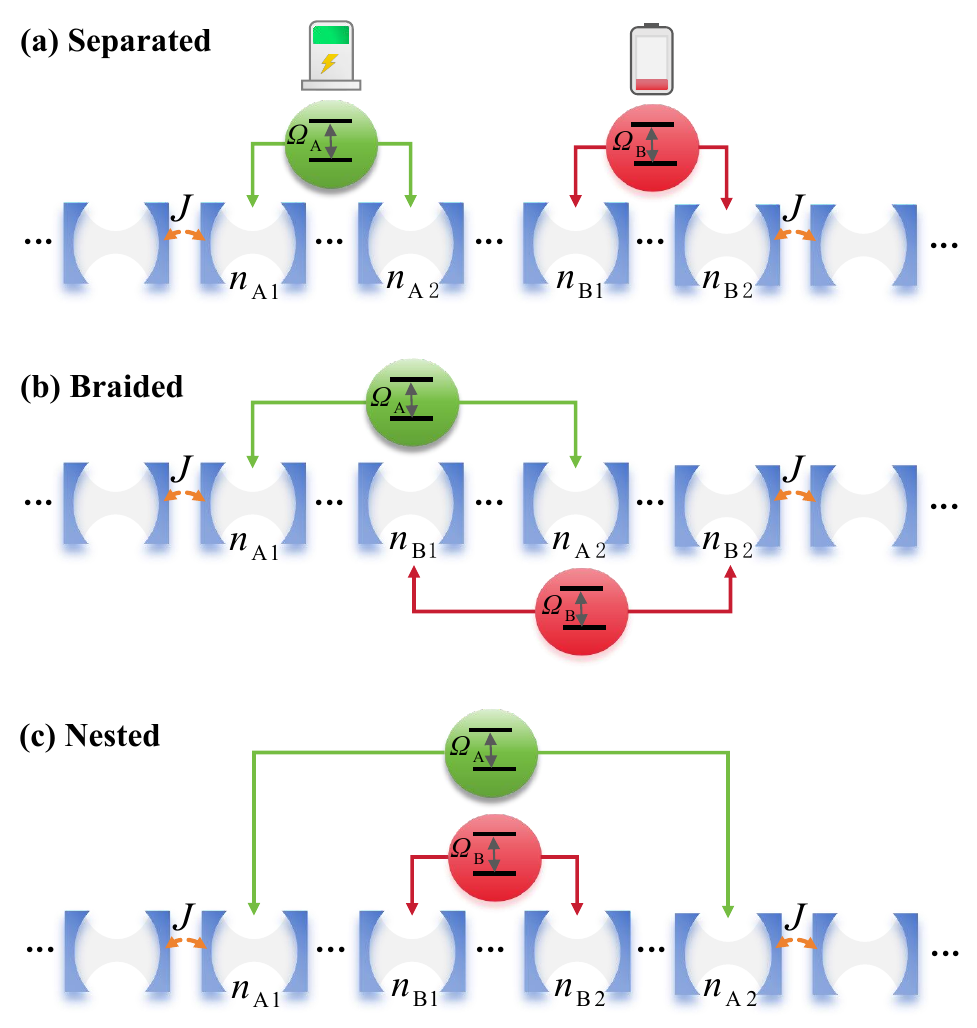}
\caption{Schematic of two giant atoms coupled to a CRW in (a) separated, (b) braided, and (c) nested configurations. Atom $A$ serves as the charger and atom $B$ as the battery, each coupled to the waveguide at two spatially separated resonator sites. The nearest-neighbor hopping amplitude is $J$.}
\label{fig:model}
\end{figure}

Figure~\ref{fig:model} illustrates a one-dimensional CRW coupled to two giant atoms, each modeled as a two-level system. Atom $A$ serves as the charger and atom $B$ as the battery. Each atom couples to two resonators at sites $n_{ml}$ with $m=A,B$ and $l=1,2$. The ordering of the four coupling points defines three geometries: separated, braided, and nested, labeled by $(n_{A1},n_{A2};n_{B1},n_{B2})$. With $\hbar=1$ and within the rotating-wave approximation, the Hamiltonian reads
\begin{align}
H={}&\omega_C\sum_j C_j^\dagger C_j
-J\sum_j(C_j^\dagger C_{j+1}+\mathrm{H.c.})\nonumber\\
&+\sum_{m}\Omega_m\sigma_m^+\sigma_m^-
+\sum_{m,l}g_{ml}(C_{n_{ml}}^\dagger\sigma_m^-+\mathrm{H.c.}).
\label{eq:H}
\end{align}
Here $C_j^\dagger$ creates a photon in resonator $j$, whose bare frequency is $\omega_C$, and $J$ is the nearest-neighbor hopping amplitude. Atom $m$ has transition frequency $\Omega_m$, with $\sigma_m^\pm$ denoting its raising and lowering operators, and couples to resonator $n_{ml}$ with strength $g_{ml}$. To isolate the effects of the coupling geometry, we assume equal real coupling strengths $g_{ml}=g$ at all contacts and identical atomic transition frequencies $\Omega_A=\Omega_B=\Omega$, unless otherwise stated. We define the dimensionless common detuning as $\delta=(\Omega-\omega_C)/J$.

For $N$ resonators with periodic boundary conditions and unit lattice spacing, we use the Fourier transform
$C_j=N^{-1/2}\sum_k\e^{\ii kj}C_k$, where $k=2\pi q/N$ lies in the first Brillouin zone and $q$ is an integer.
The Hamiltonian then becomes
\begin{align}
H={}&\sum_k\omega_k C_k^\dagger C_k+
\sum_m\Omega_m\sigma_m^+\sigma_m^-\nonumber\\
&+\frac{1}{\sqrt N}\sum_{m,k}\bigl[V_m(k)C_k^\dagger\sigma_m^-
+\mathrm{H.c.}\bigr],
\label{eq:Hk}
\end{align}
where $\omega_k=\omega_C-2J\cos k$ is the photonic dispersion and $V_m(k)$ is the momentum-dependent coupling amplitude. For equal real contact couplings, it takes the form
\begin{align}
V_m(k)&=\sum_{l=1}^2g\e^{-\ii kn_{ml}}
=2g\e^{-\ii k\bar n_m}f_m(k),\nonumber\\
f_m(k)&=\cos\frac{kd_m}{2},
\label{eq:formfactor}
\end{align}
where $\bar n_m=(n_{m1}+n_{m2})/2$ and $d_m=n_{m2}-n_{m1}$ denote the center and separation of the two coupling points of atom $m$, respectively. The signed displacement between the atomic centers is $L=\bar n_B-\bar n_A$. Thus, the coupling geometry is encoded in the single-atom form factors $f_m(k)$ and the relative propagation phase factor $\e^{-\ii kL}$.

\subsection{Projected atomic Green function}

We take the initial state to be $|A\rangle=|e_A,g_B,0\rangle$, with the charger excited, the battery in its ground state, and the waveguide in vacuum. Conservation of the total excitation number under Eq.~(\ref{eq:H}) confines the dynamics to the single-excitation sector. The corresponding battery-excited state is denoted by $|B\rangle=|g_A,e_B,0\rangle$. Projecting the full resolvent onto the atomic subspace spanned by $\{|A\rangle,|B\rangle\}$ gives \cite{Economou2006,CohenTannoudji1992}
\begin{equation}
G(z)=M^{-1}(z),\qquad
M(z)=zI-\bm{\Omega}-\Sigma(z),
\label{eq:G}
\end{equation}
where $z$ is the complex energy, $I$ is the identity matrix, $\bm{\Omega}=\operatorname{diag}(\Omega_A,\Omega_B)$, and $\Sigma(z)$ is the waveguide self-energy matrix. Its elements, obtained from Eq.~(\ref{eq:Hk}), are $\Sigma_{mm'}(z)=N^{-1}\sum_k V_m^*(k)V_{m'}(k)/(z-\omega_k)$. In the thermodynamic limit $N\to\infty$, for equal real contact couplings $g_{ml}=g$, the self-energy becomes
\begin{equation}
\Sigma_{mm'}(z)=g^2\sum_{l,l'}\mathcal G_{d_{ll'}^{mm'}}(z),
\end{equation}
where $d_{ll'}^{mm'}=|n_{ml}-n_{m'l'}|$, and $\mathcal G_d(z)$ is the bare CRW Green function between two sites separated by $d$:
\begin{align}
\mathcal G_d(z)&=\frac{\lambda^{|d|}(z)}
{\sqrt{(z-\omega_C)^2-4J^2}},\nonumber\\
\lambda(z)&=\frac{-(z-\omega_C)+
\sqrt{(z-\omega_C)^2-4J^2}}{2J}.
\label{eq:propagator}
\end{align}
We choose the physical branch of the square root with a branch cut along the propagating band $[\omega_C-2J,\omega_C+2J]$ and the asymptotic behavior $\sqrt{(z-\omega_C)^2-4J^2}\sim z-\omega_C$ as $|z|\to\infty$. Using $\lambda$ as the spectral variable, we obtain
\begin{align}
z(\lambda)&=\omega_C-J(\lambda+\lambda^{-1}),\nonumber\\
\Sigma_{mm'}(\lambda)
&=\frac{g^2}{J(\lambda^2-1)}
\sum_{l,l'}\lambda^{d_{ll'}^{mm'}+1}.
\label{eq:lambda}
\end{align}
Away from the branch cut, the physical and second Riemann sheets correspond to $|\lambda|<1$ and $|\lambda|>1$, respectively. For real energies outside the band, $|\lambda|<1$ describes the exponential spatial decay of the photonic field. Within the band, the retarded limit gives $\lambda(E+\ii0^+)=\e^{\ii k}$, with $0<k<\pi$.

For an energy $E=\omega_C-2J\cos k$ inside the band, the retarded self-energy can be decomposed as
\begin{equation}
\Sigma(E+\ii0^+)=\Delta(E)-\frac{\ii}{2}\Gamma(E),
\label{eq:split}
\end{equation}
where $\Delta(E)$ and $\Gamma(E)$ are the Hermitian coherent energy-shift and collective radiative-decay matrices, respectively:
\begin{align}
\Delta_{mm'}(E)&=\frac{g^2}{2J\sin k}
\sum_{l,l'}\sin(kd_{ll'}^{mm'}),\nonumber\\
\Gamma_{mm'}(E)&=\frac{g^2}{J\sin k}
\sum_{l,l'}\cos(kd_{ll'}^{mm'}).
\label{eq:DG}
\end{align}

\subsection{Pole expansion and transfer residues}

For the initial state $|A\rangle$, the excitation transfer amplitude $c_B(t)=\langle B|\e^{-\ii Ht}|A\rangle$ is obtained from the inverse transform of the off-diagonal Green function $G_{BA}(z)$. Following the Green-function approach to emitter dynamics in structured waveguides \cite{QiaoSong2019,Soro2023}, we deform the integration contour to obtain
\begin{equation}
c_B(t)=
\sum_{n\in\mathcal B}R_n\e^{-\ii E_nt}
+\sum_{n\in\mathcal R}R_n\e^{-\ii z_nt}
+c_B^{\rm bc}(t).
\label{eq:poleexp}
\end{equation}
Here, $\mathcal B$ indexes the distinct bound-state energies associated with BICs and BOCs on the physical sheet, while $\mathcal R$ indexes the simple resonance poles enclosed by the deformed contour on the second sheet. The coefficient $R_n$ is the residue of $G_{BA}(z)$ at the corresponding pole. Bound states contribute nondecaying amplitudes, whereas a resonance pole $z_n=E_n-\ii\Gamma_n/2$ with $\Gamma_n>0$ contributes an exponentially decaying amplitude with a population lifetime of $1/\Gamma_n$. We refer to a narrow in-band resonance associated with a weakly radiating channel as a quasibound
resonance. The remaining continuum contribution is $c_B^{\rm bc}(t)=(2\pi\ii)^{-1}\int_{\mathcal C_{\rm rem}}G_{BA}(z)\e^{-\ii zt}\,\mathrm{d}z$, where $\mathcal C_{\rm rem}$ denotes the remaining contour after extracting the resonance poles.

The off-diagonal residues determine the magnitudes and relative phases of the pole contributions to excitation transfer. For a normalized, nondegenerate bound state $|\psi_n\rangle$,
\begin{equation}
R_n=\langle B|\psi_n\rangle
\langle\psi_n|A\rangle.
\label{eq:overlap}
\end{equation}
Thus, the contribution of a bound state depends on its overlap with both the charger and the battery. More generally, for a simple zero $z_n$ of $\det M(z)$,
Eq.~(\ref{eq:G}) gives
\begin{equation}
R_n=\Res_{z=z_n}G_{BA}(z)
=\frac{[\operatorname{adj}M(z_n)]_{BA}}
{\left.\partial_z\det M(z)\right|_{z=z_n}}.
\label{eq:residue}
\end{equation}

For numerical calculations, we locate the poles by solving $\det M[z(\lambda)]=0$ using Eqs.~(\ref{eq:G}) and (\ref{eq:lambda}). Multiplying $M[z(\lambda)]$ by $\lambda(\lambda^2-1)/J$ clears the denominators. We exclude $\lambda=0,\pm1$ and examine the band edges separately. Each remaining root $\lambda_n$ is mapped to $z_n=z(\lambda_n)$ and checked against the original matrix on the corresponding Riemann sheet. Real out-of-band poles with $|\lambda_n|<1$ correspond to BOCs, whereas resonance poles satisfy $|\lambda_n|>1$ and $\operatorname{Im}z_n<0$. In-band real poles on the unit circle must additionally satisfy the radiation-zero condition to qualify as BICs. Away from the band edges, $R_n$ can also be evaluated by integrating
$G_{BA}[z(\lambda)]z'(\lambda)/(2\pi\ii)$ along a positively oriented contour enclosing only $\lambda_n$, where $z'(\lambda)=J(\lambda^{-2}-1)$.

\subsection{Battery population and ergotropy}

The excited-state population of atom $m$ is
$P_m(t)=|\langle m|\e^{-\ii Ht}|A\rangle|^2$, and the energy stored in the battery relative to its bare ground state is $E_B(t)=\Omega_B P_B(t)$. Since the total excitation number is conserved and the initial state contains a single excitation, tracing out the charger and waveguide yields a diagonal battery state, $\rho_B(t)=[1-P_B(t)]|g_B\rangle\langle g_B|+P_B(t)|e_B\rangle\langle e_B|$. The corresponding bare local ergotropy, defined as the maximum work extractable from this reduced state by a cyclic unitary acting on the battery, is \cite{Allahverdyan2004}
\begin{equation}
W_B(t)=\Omega_B\max\{2P_B(t)-1,0\}.
\label{eq:ergotropy}
\end{equation}
The ergotropy is positive only for $P_B(t)>1/2$ and excludes interaction-switching and extraction costs. We characterize charging by the maximum population $P_B^{\max}$ within a given time window and the arrival time $t^*$ of the first main charging peak.

\section{Pole spectra and excitation transfer}
\label{sec:spectrum}

Using the projected Green function introduced in Sec.~\ref{sec:model}, we examine how the coupling geometry shapes the pole spectrum. Within the band, we determine the conditions for BIC formation and derive the linewidths of resonances near radiation zeros. We then establish the band-edge thresholds for BOC formation. Finally, we relate the bound-state spectrum to the long-time battery population through the off-diagonal residues.

\begin{figure*}[t]
\centering
\includegraphics[width=0.8\linewidth]{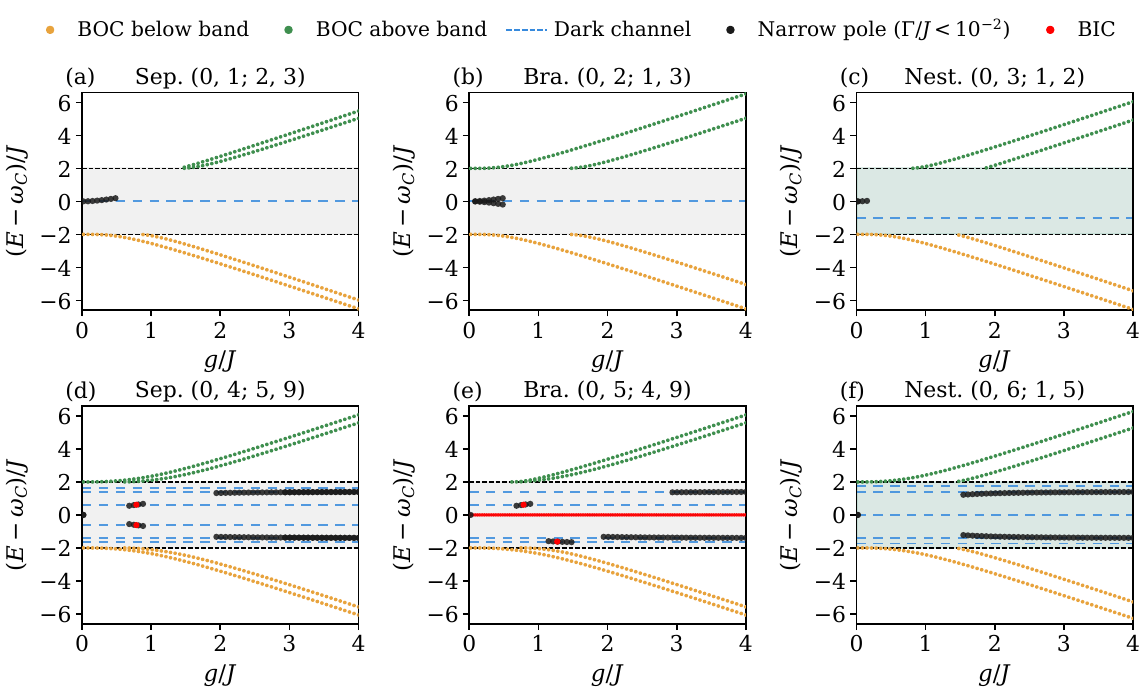}
\caption{Pole energies versus $g/J$ at $\delta=0$ for compact (a)-(c) and extended (d)-(f) geometries. Columns correspond to separated, braided, and nested configurations, from left to right. Black dashed lines mark the band edges. Orange and green dots denote BOCs below and above the band, respectively. Blue dashed lines mark radiation zeros. Shading in (c) and (f) indicates that a dark vector exists at every in-band energy. Black dots show the real parts of resonance poles with $\Gamma_{\rm pole}/J<10^{-2}$. Red markers denote BICs, including the band-center branch in (e).}
\label{fig:spectrum}
\end{figure*}

\subsection{Radiation zeros and the BIC condition}

At $E=\omega_C-2J\cos k$ with $0<k<\pi$, an atomic superposition $u=(u_A,u_B)^T$ is dark if its emission amplitudes vanish in both propagation directions,
\begin{equation}
\mathcal C(k)u=0,\qquad
\mathcal C(k)=
\begin{pmatrix}
V_A(k)&V_B(k)\\
V_A(-k)&V_B(-k)
\end{pmatrix}.
\label{eq:Cmatrix}
\end{equation}
Equation~(\ref{eq:DG}) gives $\Gamma(E)=\mathcal C^\dagger(k)\mathcal C(k)/(2J\sin k)$. Thus, a nonzero dark vector exists exactly when $\det\mathcal C(k)=0$. Using Eq.~(\ref{eq:formfactor}), we find
\begin{equation}
\det\mathcal C(k)
=8\ii g^2 f_A(k)f_B(k)\sin(kL)=0.
\label{eq:darkcondition}
\end{equation}
A zero of $f_m(k)$ cancels emission from the two contacts of atom $m$. When both form factors are nonzero, $\sin(kL)=0$ allows the two atoms to cancel each other's emission. In particular, $L=0$ in the centered nested geometries, explaining the shaded bands in Figs.~\ref{fig:spectrum}(c) and \ref{fig:spectrum}(f). If both form factors vanish, the entire atomic subspace is dark.

A radiation zero ensures that the atomic superposition $u$ does not radiate into either propagation direction. However, the coherent energy shift $\Delta(E)$ may couple this dark state to a radiative channel or shift its energy away from the radiation zero. A BIC therefore requires the same vector $u$ to satisfy the dressed eigenvalue equation at the radiation-zero energy. From Eqs.~(\ref{eq:G}) and (\ref{eq:split}), the two conditions read
\begin{equation}
\begin{aligned}
\Gamma(E_{\BIC})u&=0,\\
[E_{\BIC}I-\bm{\Omega}-\Delta(E_{\BIC})]u&=0.
\end{aligned}
\label{eq:BIC}
\end{equation}
Writing $\Delta(E)=(g^2/J)K(k)$ separates the coupling scale from the geometric factor
\begin{equation}
K_{mm'}(k)=\frac{1}{2\sin k}
\sum_{l,l'}\sin\!\left(kd_{ll'}^{mm'}\right).
\label{eq:K}
\end{equation}
For identical atoms, a dark vector $u_D$ at $k_D$
must also be an eigenvector of $K(k_D)$
to support a BIC. If its eigenvalue is $\chi_D$, the second condition in Eq.~(\ref{eq:BIC}) reduces to $\mu_D=0$, where
\begin{equation}
\mu_D=\frac{\Omega-E_D}{J}
+\left(\frac{g}{J}\right)^2\chi_D,\ \ 
E_D=\omega_C-2J\cos k_D.
\label{eq:mismatch}
\end{equation}

To examine how the contact geometry and coupling strength affect BIC formation, we fix the bare atomic frequency at the band center ($\delta=0$) and vary $g/J$ in Fig.~\ref{fig:spectrum}. We compare compact geometries with four consecutive contact sites and extended geometries with larger contact separations. At $\delta=0$, the energy-matching
condition reduces to $(g/J)^2\chi_D=-2\cos k_D$.
For the compact geometries [Figs.~\ref{fig:spectrum}(a)-\ref{fig:spectrum}(c)], no BIC exists for $g>0$.
In the separated and braided geometries, the only in-band radiation zero occurs at $k_D=\pi/2$, where the dark channels have $\chi_D=1$ and $\chi_D=\pm1$,
respectively. The coherent energy shifts thus prevent
energy matching. In the nested geometry, a dark channel exists throughout the band, but coherent mixing with the bright channel prevents its dark vector from being an eigenvector of $K(k)$.
In contrast, the extended separated and braided geometries support BICs at discrete off-center energies. For the separated geometry [Fig.~\ref{fig:spectrum}(d)], the matching condition is satisfied simultaneously at $k_D/\pi=2/5$ and $3/5$ for $g/J\simeq0.7862$, yielding two BICs at $(E_D-\omega_C)/J\simeq\pm0.618$. For the braided geometry [Fig.~\ref{fig:spectrum}(e)], two off-center BICs occur at normalized energies $0.618$ and $-1.618$ for $g/J\simeq0.7862$ and $1.2720$, respectively. Moreover, its antisymmetric channel has $\chi_D=0$ at $k_D=\pi/2$, so the band-center BIC persists for all $g>0$. The extended nested geometry [Fig.~\ref{fig:spectrum}(f)], however, admits no BIC over $0<g/J\leq4$.

\subsection{Resonance linewidths near radiation zeros}

The black dots in Fig.~\ref{fig:spectrum} mark
in-band resonances with
$0<\Gamma_{\rm pole}/J<10^{-2}$. This plotting cutoff highlights finite-linewidth poles
whose population decay times exceed $100/J$.
Exact BICs have zero linewidth and are marked separately.
Near a radiation zero, the resonance linewidth depends
on both the energy mismatch and the coupling between
dark and bright channels.
We first derive the linewidth associated with the
mismatch defined in Eq.~(\ref{eq:mismatch}) in the
absence of channel mixing and then examine how the
contact geometry modifies the decay.

Consider a normalized dark vector $u_D$ that remains
an eigenvector of $\Sigma(z)$ near $E_D$.
For identical atoms, this channel evolves independently,
and Eq.~(\ref{eq:G}) reduces to the scalar pole equation
$F_D(z)\equiv z-\Omega-\Sigma_D(z)=0$, where
$\Sigma_D(z)=u_D^\dagger\Sigma(z)u_D$.
To determine the dressed energy, we first solve the
real equation $E_0-\Omega-\Delta_D(E_0)=0$, with
$\Delta_D(E)=u_D^\dagger\Delta(E)u_D$.
For a small mismatch, expanding $\Delta_D(E_0)$ about
$E_D$ and using
$\Omega+\Delta_D(E_D)-E_D=J\mu_D$ from
Eq.~(\ref{eq:mismatch}) gives
\begin{equation}
E_0-E_D\simeq Z_DJ\mu_D,\qquad
Z_D=[1-\Delta_D'(E_D)]^{-1}.
\label{eq:dressed_shift}
\end{equation}
The energy dependence of the coherent self-energy thus
renormalizes the displacement from the radiation zero.

We next determine how this displacement restores
radiative decay.
Keeping $u_D$ fixed as $k$ varies, we define the
dimensionless emission amplitudes in the two propagation
directions as
$a_\pm(k)=\sum_{m,l}u_{D,m}\e^{\mp\ii kn_{ml}}$.
By Eq.~(\ref{eq:Cmatrix}),
$\mathcal C(k)u_D=g(a_+(k),a_-(k))^T$.
At a simple radiation zero inside the band,
$a_\pm(k_D)=0$ and at least one of the derivatives
$a_\pm'(k_D)$ is nonzero.
Expanding about $k_D$ gives
$a_\pm(k)=a_\pm'(k_D)(k-k_D)+O[(k-k_D)^2]$.
Writing $x=(E-E_D)/J$, we obtain
$k-k_D=x/(2\sin k_D)+O(x^2)$ from the dispersion
relation. Using Eq.~(\ref{eq:DG}), we then find
\begin{align}
\Gamma_D(E)
&\equiv u_D^\dagger\Gamma(E)u_D=\frac{g^2}{2J\sin k}
\left[|a_+(k)|^2+|a_-(k)|^2\right]\nonumber\\
&=\frac{g^2}{J}
\left[\eta_D x^2+O(x^3)\right],
\label{eq:projected_rate}
\end{align}
where
$\eta_D=[|a_+'(k_D)|^2+|a_-'(k_D)|^2]/
(8\sin^3 k_D)$.
The linear variation of the emission amplitudes
therefore leads to a quadratic dependence of the
radiative rate on the energy displacement.

To obtain the resonance linewidth, we analytically
continue the inverse Green function $F_D(z)$ to
the second sheet.
For a narrow, isolated resonance, expanding the pole
equation $F_D^{\rm II}(z_{\rm p})=0$ about $E_0$
gives
\begin{align}
z_{\rm p}-E_0
\simeq-\frac{F_D^{\rm II}(E_0)}
{F_D^{{\rm II}\prime}(E_0)}
=\frac{-\ii\Gamma_D(E_0)/2}
{1-\Delta_D'(E_0)+\ii\Gamma_D'(E_0)/2},
\end{align}
where the second equality follows from
Eq.~(\ref{eq:split}) and the defining equation
for $E_0$.
Here, the second-sheet boundary values are obtained
by continuing the retarded self-energy across the
band cut.
As $E_0\to E_D$, Eq.~(\ref{eq:projected_rate})
implies that $\Gamma_D'(E_0)$ vanishes linearly,
whereas $1-\Delta_D'(E_0)$ approaches $Z_D^{-1}$.
For finite positive $Z_D$, taking the imaginary part
and using Eqs.~(\ref{eq:dressed_shift}) and
(\ref{eq:projected_rate}) yields, to leading order
in $\mu_D$,
\begin{equation}
\Gamma_{\rm pole}\equiv -2\operatorname{Im}z_{\rm p}
\simeq Z_D\Gamma_D(E_0)
\simeq Z_D^3\frac{g^2}{J}\eta_D\mu_D^2.
\label{eq:width_mismatch}
\end{equation}
Two powers of $Z_D$ arise from the squared dressed
energy displacement and the third from the slope
of the inverse Green function.

For the compact separated and braided geometries
[Figs.~\ref{fig:spectrum}(a) and
\ref{fig:spectrum}(b)], the self-energy matrix is
symmetric with equal diagonal elements.
Hence, the symmetric and antisymmetric states
$u_\pm=(1,\pm1)^T/\sqrt{2}$ form independent
channels.
At $k_D=\pi/2$, only $u_+$ is dark for separated
contacts, whereas both channels are dark for braided
contacts.
For these three dark channels, expanding
Eq.~(\ref{eq:DG}) about $E_D=\omega_C$ gives
$\Delta_D(E)=(g^2/J)[\chi_D-x+O(x^2)]$ and
$\Gamma_D(E)=(g^2/J)[x^2+O(x^3)]$.
Comparison with Eqs.~(\ref{eq:dressed_shift}) and
(\ref{eq:projected_rate}) gives
$Z_D=(1+g^2/J^2)^{-1}$ and $\eta_D=1$.
At bare resonance, Eq.~(\ref{eq:mismatch}) reduces
to $\mu_D=\chi_D(g/J)^2$, with $|\chi_D|=1$.
Substituting these results into
Eqs.~(\ref{eq:dressed_shift}) and
(\ref{eq:width_mismatch}), we obtain
\begin{align}
\operatorname{Re}z_{\rm p}-\omega_C
&\simeq\chi_D Z_Dg^2/J,\nonumber\\
\Gamma_{\rm pole}&\simeq Z_D^3g^6/J^5.
\label{eq:g6}
\end{align}
The coherent energy shift produces a dimensionless
displacement of order $(g/J)^2$ from the radiation
zero. Its quadratic contribution to the radiative
rate supplies a factor of $(g/J)^4$ in addition to
the prefactor $g^2/J$, yielding the sixth-power
linewidth scaling.

Equation~(\ref{eq:g6}) accounts for the distinct
resonance branches in Figs.~\ref{fig:spectrum}(a)
and \ref{fig:spectrum}(b).
For separated contacts, $\chi_+=1$ gives a long-lived
resonance above the band center.
For braided contacts, $\chi_\pm=\pm1$ gives a pair
of resonances on opposite sides of the radiation zero,
with a splitting $\Delta E\simeq2Z_Dg^2/J$.
At weak coupling, this splitting greatly exceeds
the linewidth, allowing coherent exchange over many
oscillation periods before appreciable radiative
decay~\cite{Soro2023,QiaoZhao2026}.

The compact nested geometry
[Fig.~\ref{fig:spectrum}(c)] illustrates the effect
of dark-bright mixing.
Although a dark vector exists throughout the band,
the band-center dark state $u_+$ is coherently
coupled to the bright state $u_-$.
From Eq.~(\ref{eq:DG}), the coupling matrix element
is $u_+^\dagger\Delta(\omega_C)u_-=-g^2/J$,
of the same order as the bright-channel decay rate.
Consequently, Eq.~(\ref{eq:width_mismatch}) no longer
applies.
At bare resonance, diagonalizing the full self-energy
matrix $\Sigma(\omega_C+\ii0^+)$ gives, to leading
order in $g/J$,
$z_\pm-\omega_C\simeq
g^2\left(-\ii\pm\sqrt{1+2\ii}\right)/J.
$
The corresponding linewidths are approximately
$0.428g^2/J$ and $3.572g^2/J$.
Dark-bright mixing thus restores radiative decay
of order $g^2/J$. At $g=0.1J$, the narrower resonance in
Fig.~\ref{fig:spectrum}(c) has
$\Gamma/J\simeq0.00417$, more than three orders
of magnitude larger than the linewidth of the
compact braided doublet at the same coupling.

The extended geometries exhibit narrow resonances
both near and away from the band center
[Figs.~\ref{fig:spectrum}(d)-\ref{fig:spectrum}(f)].
For separated and braided contacts, tuning $g/J$
toward an isolated BIC brings the corresponding
resonance closer to a radiation zero, with its
linewidth vanishing as $\mu_D^2$ according to
Eq.~(\ref{eq:width_mismatch}).
In the braided geometry [Fig.~\ref{fig:spectrum}(e)],
these resonances coexist with the band-center BIC.
At larger $g/J$, additional narrow resonance branches
appear in all three geometries, including the nested
geometry [Fig.~\ref{fig:spectrum}(f)], for which no
BIC occurs over the coupling range considered.
The presence of these branches extends beyond the
weak-coupling regime described by Eq.~(\ref{eq:g6}).

\subsection{Band-edge thresholds for BOC formation}
\label{sec:boc_conditions}

\begin{table}[t]
\caption{Positive BOC thresholds for equal real contact couplings
and $|\delta|<2$. Separated and braided contacts have $d_A=d_B=d$.
Centered nested contacts have $L=0$ and $d_A>d_B$ of the same parity.
$N_{\rm BOC}$ gives the number of states in the indicated gap as
$g$ increases from $0^+$. Each new state is counted only for
$g>g_c$, and $0\to2$ denotes a shared threshold.
For the nested upper edge,
$D_\pm=d_A+d_B\pm\sqrt{(d_A-d_B)^2+4d_B^2}$.}
\label{tab:boc_conditions}
\label{tab:boc-thresholds}
\centering
\footnotesize
\setlength{\tabcolsep}{3pt}
\renewcommand{\arraystretch}{1.55}
\begin{ruledtabular}
\begin{tabular}{@{}cccc@{}}
Geometry & Band edge
& \shortstack{Thresholds\\$(g_c/J)^2$}
& $N_{\rm BOC}$ \\
\hline
          & Lower           & $\frac{2+\delta}{2L-d}$ & $1\to2$ \\
Separated & Upper, $d$ odd  & $\frac{2-\delta}{d}$    & $0\to2$ \\
          & Upper, $d$ even & $\frac{2-\delta}{2L-d}$ & $1\to2$ \\
\hline
          & Lower           & $\frac{2+\delta}{L}$    & $1\to2$ \\
Braided   & Upper, $d$ odd  & $\frac{2-\delta}{2d-L},\ \frac{2-\delta}{L}$
                            & $0\to1\to2$ \\
          & Upper, $d$ even & $\frac{2-\delta}{L}$    & $1\to2$ \\
\hline
          & Lower             & $\frac{2(2+\delta)}{d_A-d_B}$ & $1\to2$ \\
Nested    & Upper, $d_B$ odd  & $\frac{2(2-\delta)}{D_\pm}$   & $0\to1\to2$ \\
          & Upper, $d_B$ even & $\frac{2(2-\delta)}{d_A-d_B}$ & $1\to2$ \\
\end{tabular}
\end{ruledtabular}
\end{table}

Outside the propagating band, $|E-\omega_C|>2J$, the
self-energy is real. BOCs correspond to physical-sheet
poles satisfying $\det M(E)=0$, with $M(E)$ defined in
Eq.~(\ref{eq:G}). We restrict the threshold analysis
to $|\delta|<2$, for which the bare atomic frequency
lies strictly inside the band.

Since $\Sigma'(E)\preceq0$ in either gap, each eigenvalue
of $M(E)$ increases strictly with $E$ and can cross zero
at most once per gap. The signs at the band edge and at
the corresponding infinity thus determine the BOC count
\cite{Calajo2016,ZhaoWang2020,JiaYu2024}. A divergent
self-energy eigenvalue at a band edge yields a BOC for
arbitrarily small $g>0$. For a finite edge eigenvalue,
the pole condition at the edge determines the threshold
above which the pole lies strictly in the gap.

For separated and braided contacts with $d_A=d_B=d$,
the contact ordering determines the propagation distances
in $\Sigma_{AB}$, and the symmetric and antisymmetric
channels satisfy
\begin{equation}
E_\pm-\Omega-\Sigma_\pm(E_\pm)=0,\qquad
\Sigma_\pm(E)=\Sigma_{AA}(E)\pm\Sigma_{AB}(E).
\label{eq:boc_pm}
\end{equation}
For centered nested contacts, the thresholds follow from
the eigenvalues of the full self-energy matrix.

At the lower edge, the two contacts of each atom interfere
constructively, producing a rank-one divergence. At the
upper edge, they interfere destructively for odd
separations and constructively for even separations.
For the same-parity geometries considered here, the
upper-edge self-energy therefore has two finite eigenvalues
for odd separations and one divergent eigenvalue for even
separations. The edge limits of Eq.~(\ref{eq:lambda})
give the thresholds in Table~\ref{tab:boc-thresholds},
which recover the resonant results of Ref.~\cite{JiaYu2024}
at $\delta=0$.

At $\delta=0$, all six geometries in
Fig.~\ref{fig:spectrum} support a lower-gap BOC
(orange) for any $g>0$, whose energy approaches
the lower band edge as $g\to0^+$.
A second BOC appears above a geometry-dependent
threshold given in Table~\ref{tab:boc-thresholds}.
For example, $g_c/J=\sqrt{2/3}$ for compact
separated contacts [Fig.~\ref{fig:spectrum}(a)]
and $1/\sqrt{3}$ for extended separated contacts
[Fig.~\ref{fig:spectrum}(d)].

For even contact separations
[Figs.~\ref{fig:spectrum}(b), \ref{fig:spectrum}(d),
and \ref{fig:spectrum}(f)], the upper-gap BOCs
(green) have the same counts and thresholds as
the lower-gap BOCs at $\delta=0$.
For odd separations, both upper-gap thresholds
are finite. The two BOCs share the threshold
$g_c/J=\sqrt{2}$ in the compact separated geometry
[Fig.~\ref{fig:spectrum}(a)].
They appear successively at $g_c/J\simeq0.765$
and $1.848$ in the compact nested geometry
[Fig.~\ref{fig:spectrum}(c)] and at
$g_c/J=1/\sqrt{3}$ and $1/\sqrt{2}$ in the
extended braided geometry [Fig.~\ref{fig:spectrum}(e)].
At $g=4J$, each compact geometry supports two BOCs
per gap.

\subsection{Transfer residues and long-time population}

Both narrow resonances and bound states can contribute
to excitation transfer through the off-diagonal
residues in Eq.~(\ref{eq:poleexp}).
Their lifetimes determine how long these contributions
persist, while the residue magnitudes and relative
phases govern their interference.
For a nondegenerate bound state, Eq.~(\ref{eq:overlap})
gives $|R_n|=\sqrt{Z_{A,n}Z_{B,n}}$, where
$Z_{m,n}=|\langle m|\psi_n\rangle|^2$.
At fixed total atomic weight, the transfer residue
is largest when the excitation is equally distributed
between the two atoms.
For a degenerate bound energy, the contributions from
all states in the eigenspace must be summed coherently
and can cancel even when both atoms have finite weight.

In an infinite waveguide without intrinsic loss,
the resonance and continuum contributions in
Eq.~(\ref{eq:poleexp}) decay at long times.
The remaining transfer amplitude is determined by
the distinct bound energies of BICs and BOCs,
\begin{align}
c_B(t)&=\sum_{n\in\mathcal B}R_n\e^{-\ii E_nt}
+o(1),\qquad t\to\infty,\nonumber\\
\limsup_{t\to\infty}P_B(t)
&\leq\biggl(\sum_{n\in\mathcal B}|R_n|\biggr)^2.
\label{eq:bound}
\end{align}
The upper bound follows from the triangle inequality
and is approached when the contributing amplitudes
align in phase.
Interference between distinct bound energies can
sustain population oscillations at their difference
frequencies.

If only one bound energy contributes, the battery
population approaches $|R_n|^2$.
For a nondegenerate bound state, normalization requires
$Z_{A,n}+Z_{B,n}\leq1$, since part of the excitation
may reside in the waveguide. Hence,
$|R_n|^2=Z_{A,n}Z_{B,n}
\leq(Z_{A,n}+Z_{B,n})^2/4
\leq1/4$.
The same bound holds for a degenerate energy by
choosing a basis in which only one state overlaps
with the initial state $|A\rangle$.
Thus, a single contributing bound energy can sustain
a finite battery population but cannot yield positive
long-time local ergotropy by Eq.~(\ref{eq:ergotropy}).
Larger populations can arise through constructive
interference between distinct pole contributions,
as examined in Sec.~\ref{sec:charge}.

\section{Charging and detuning control}
\label{sec:charge}

\begin{figure*}[t]
\centering
\includegraphics[width=0.8\linewidth]{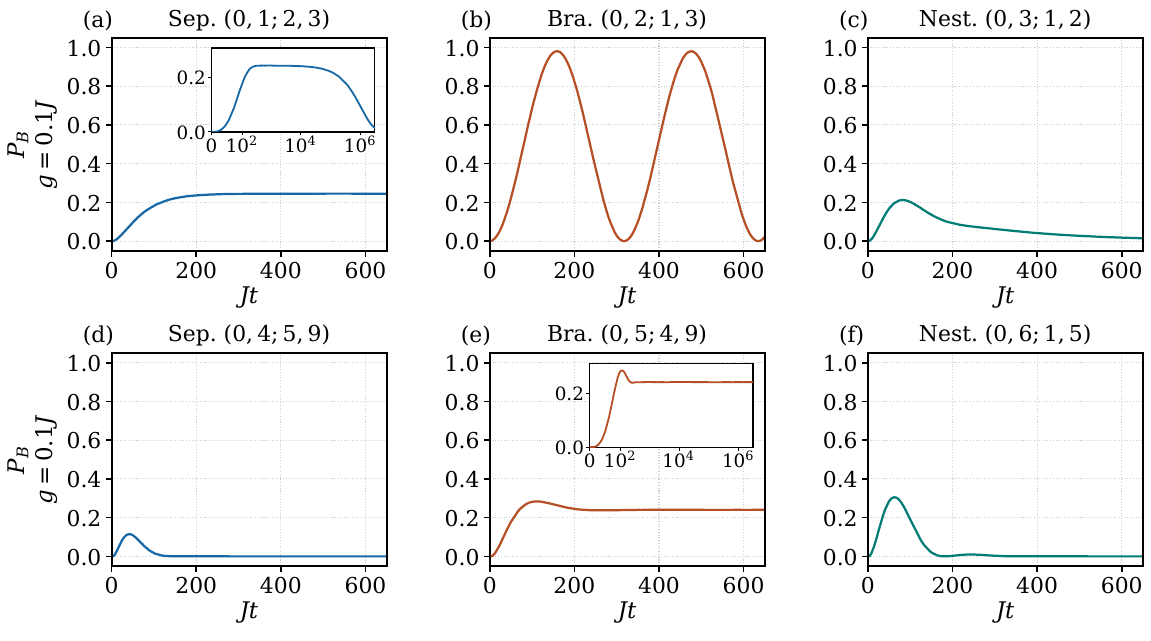}
\caption{Battery population $P_B(t)$ at $g=0.1J$ and
$\delta=0$ for the initial state $|e_A,g_B,0\rangle$.
Rows show compact (top) and extended (bottom) geometries,
with separated, braided, and nested contacts from left
to right. The compact braided geometry (b) exhibits
near-complete excitation transfer through a narrow
resonance doublet. The insets extend the dynamics to
$Jt=3\times10^6$ on a shifted logarithmic time axis,
revealing the metastable plateau in (a) and persistent
BIC-induced population in (e).}
\label{fig:weakdyn}
\end{figure*}

\begin{figure*}[t]
\centering
\includegraphics[width=0.8\linewidth]{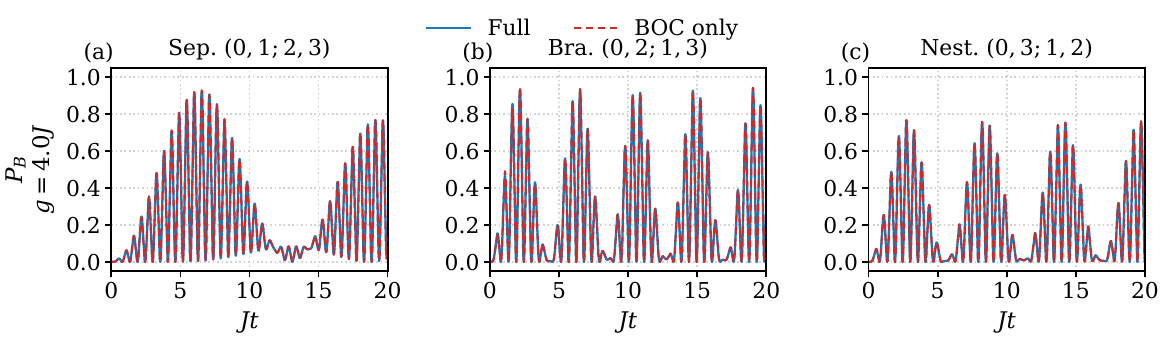}
\caption{Battery population $P_B(t)$ at $g=4J$ and
$\delta=0$ for the initial state $|e_A,g_B,0\rangle$
in the compact (a) separated, (b) braided, and
(c) nested geometries. The coherent contribution of
four BOCs (red dashed curves) closely reproduces the
full dynamics (blue solid curves), demonstrating the
dominant role of BOCs in strong-coupling charging.}
\label{fig:strongdyn}
\end{figure*}

Building on the spectral analysis in Sec.~\ref{sec:spectrum},
we examine how the pole energies, linewidths, and transfer
residues govern battery charging. At weak coupling, we
distinguish transient excitation transfer mediated by
narrow resonances from persistent bound-state contributions.
At strong coupling, we assess the role of interference
among BOCs. Finally, we investigate how common detuning
controls the peak battery population and charging time.

To approximate the infinite-waveguide dynamics, we
propagate Eq.~(\ref{eq:H}) on finite open chains
sufficiently long to render boundary reflections
negligible over the time windows shown in the main
panels of Fig.~\ref{fig:weakdyn} and in
Fig.~\ref{fig:strongdyn}. For the insets in
Figs.~\ref{fig:weakdyn}(a) and \ref{fig:weakdyn}(e),
we extend the dynamics beyond $Jt=650$ using the
infinite-waveguide Green function.

\subsection{Weak coupling: coherent exchange and population trapping}

Figure~\ref{fig:weakdyn} compares the charging dynamics
of the six geometries at $g=0.1J$ and $\delta=0$.
The compact braided geometry
[Fig.~\ref{fig:weakdyn}(b)] exhibits nearly complete
excitation transfer, whereas the other five geometries
remain below population inversion.
To explain this difference, we relate the pole spectra
in Fig.~\ref{fig:spectrum} to the transfer amplitudes
in Eq.~(\ref{eq:poleexp}).

\emph{Coherent exchange through a resonance doublet.}---%
The large oscillations in Fig.~\ref{fig:weakdyn}(b)
originate from the two narrow resonance branches in
Fig.~\ref{fig:spectrum}(b).
At $g=0.1J$, the symmetric and antisymmetric poles
lie at $(E_\pm-\omega_C)/J\simeq\pm0.0099015$,
with a common linewidth
$\Gamma/J\simeq9.66\times10^{-7}$.
Their small linewidths account for the long lifetime
of the oscillations, while their transfer residues
determine the exchange amplitude.

For the independent channels
$u_\pm=(1,\pm1)^T/\sqrt{2}$, the off-diagonal element
of the Green function in Eq.~(\ref{eq:G}) becomes
\begin{equation*}
G_{BA}(z)=\frac12\left[
\frac{1}{z-\Omega-\Sigma_+(z)}
-\frac{1}{z-\Omega-\Sigma_-(z)}
\right],
\end{equation*}
where $\Sigma_\pm(z)=\Sigma_{AA}(z)\pm\Sigma_{AB}(z)$.
Evaluating the residues at $z_\pm$ gives
$R_\pm=\pm\{2[1-\Sigma_\pm'(z_\pm)]\}^{-1}
\simeq\pm Z_D/2$, with $|R_\pm|\simeq0.495$.
Retaining this pair in Eq.~(\ref{eq:poleexp}) and
using $R_-\simeq-R_+$, we obtain
$c_B(t)\simeq R_+\e^{-\Gamma t/2}
(\e^{-\ii E_+t}-\e^{-\ii E_-t})$.
The battery population is therefore
\begin{equation}
P_B(t)\simeq4|R_+|^2\e^{-\Gamma t}
\sin^2\!\left(\frac{\Delta E\,t}{2}\right),
\label{eq:weakPB}
\end{equation}
where $\Delta E=E_+-E_-\simeq2Z_Dg^2/J$.
The nearly opposite residues give destructive
interference initially and constructive interference
when the relative dynamical phase reaches $\pi$.
The peak population scale is then
$4|R_+|^2\simeq Z_D^2$.

The first maximum of Eq.~(\ref{eq:weakPB}) satisfies
$\tan(\Delta E\,t^*/2)=\Delta E/\Gamma$.
Using Eq.~(\ref{eq:g6}), we find
\begin{equation}
\frac{\Gamma}{\Delta E}\simeq
\frac{Z_D^2}{2}\left(\frac{g}{J}\right)^4\ll1,
\qquad
t^*\simeq\frac{\pi}{\Delta E}.
\label{eq:weaktime}
\end{equation}
Thus, $\Gamma t^*\ll1$, and radiative loss is
negligible during the first exchange.
The two-pole approximation predicts
$P_B\simeq0.980$ at $Jt^*\simeq158.6$, in close
agreement with the first main peak of the full
dynamics, $P_B\simeq0.981$ at $Jt\simeq159.6$
[Fig.~\ref{fig:weakdyn}(b)].
The corresponding bare local ergotropy is
$W_B/\Omega_B\simeq0.963$
[Eq.~(\ref{eq:ergotropy})].
The finite linewidth of the doublet ultimately
damps the exchange oscillations.

\emph{Transient and persistent population plateaus.}---%
The compact separated and extended braided geometries
[Figs.~\ref{fig:weakdyn}(a) and \ref{fig:weakdyn}(e)]
develop similar plateaus near $P_B=0.24$.
The insets reveal their different lifetimes, which
follow from the distinct poles in
Figs.~\ref{fig:spectrum}(a) and \ref{fig:spectrum}(e).

The compact separated and braided geometries share
the same symmetric-channel self-energy because all
four contact sites enter this channel with equal
amplitudes.
For separated contacts, however, the antisymmetric
resonance has a linewidth of $0.0402J$ and decays
rapidly. The remaining symmetric resonance gives
$P_B(t)\simeq|R_+|^2\e^{-\Gamma_+t}$, producing
a plateau near $0.245$, approximately one-quarter
of the peak population in Fig.~\ref{fig:weakdyn}(b).
Its population lifetime,
$1/\Gamma_+\simeq1.04\times10^6/J$, accounts for
the subsequent decay in Fig.~\ref{fig:weakdyn}(a).
At long times, only the lower-gap BOC survives,
with $|R_{\rm BOC}|\simeq1.86\times10^{-4}$,
leaving a population of approximately
$3.45\times10^{-8}$.

For the extended braided geometry
[Fig.~\ref{fig:spectrum}(e)], the antisymmetric
channel supports a band-center BIC.
Since $\Sigma_-'(\omega_C)=-2g^2/J^2$, its transfer
residue is
$R_{\rm BIC}=-1/[2(1+2g^2/J^2)]\simeq-0.490$.
Interference with the bright resonance raises the
population to $0.284$ near $Jt=112$
[Fig.~\ref{fig:weakdyn}(e)].
After the resonance decays, the BIC contribution
$|R_{\rm BIC}|^2\simeq0.240$ persists, close to
the single-energy upper bound of $1/4$ derived
in Sec.~\ref{sec:spectrum}.
The lower-gap BOC has a much smaller residue,
$|R_{\rm BOC}|\simeq1.65\times10^{-4}$.
Its interference with the BIC produces residual
oscillations of amplitude
$2|R_{\rm BIC}R_{\rm BOC}|\simeq1.62\times10^{-4}$
about $0.2403$.

\emph{Radiative leakage.}---%
In the compact and extended nested geometries
[Figs.~\ref{fig:spectrum}(c) and
\ref{fig:spectrum}(f)], coherent mixing with the
bright channel leads to appreciable radiative decay.
In the extended separated geometry
[Fig.~\ref{fig:spectrum}(d)], both resonances lie
away from the radiation zeros.
For two resonances with linewidths $\Gamma_1$ and
$\Gamma_2$, Eq.~(\ref{eq:poleexp}) gives an
interference term that decays at the rate
$\bar{\Gamma}=(\Gamma_1+\Gamma_2)/2$.
The ratios $\bar{\Gamma}/\Delta E$ are approximately
$0.775$, $0.900$, and $0.551$ for the geometries in
Figs.~\ref{fig:weakdyn}(c), \ref{fig:weakdyn}(d),
and \ref{fig:weakdyn}(f), respectively, compared
with $4.88\times10^{-5}$ for the compact braided
geometry.
Radiative decay therefore substantially attenuates
coherent exchange, limiting the corresponding peak
populations to $0.212$, $0.115$, and $0.306$.

Among the six geometries at these parameters,
only the compact braided geometry combines large,
nearly opposite transfer residues with linewidths
much smaller than the resonance splitting.
This combination enables population inversion and
positive bare local ergotropy within the observation
window.

\subsection{Strong coupling: charging through interference among bound states}
\begin{figure*}[t]
\centering
\includegraphics[width=0.8\linewidth]{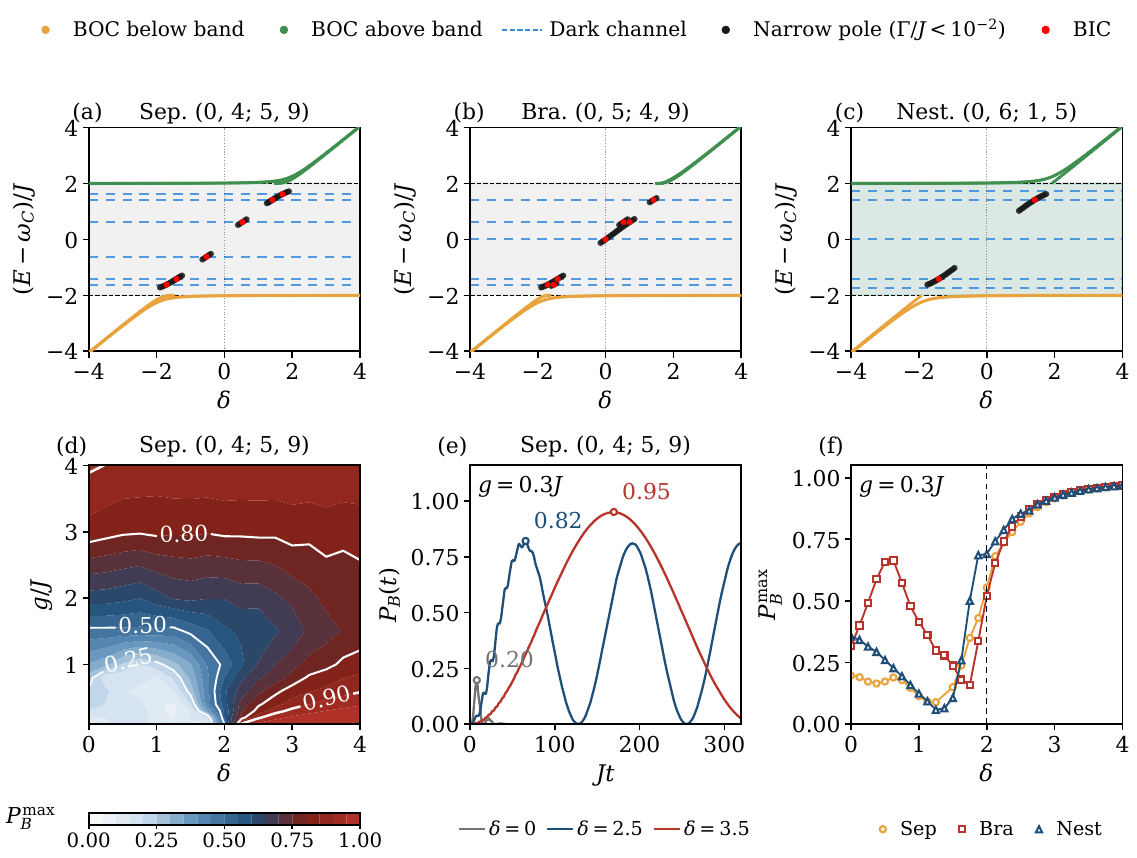}
\caption{Pole spectra and charging dynamics versus
common detuning for the extended geometries.
(a)-(c) Pole spectra at $g=0.3J$ for separated
$(0,4;5,9)$, braided $(0,5;4,9)$, and nested
$(0,6;1,5)$ contacts, respectively, with markers
as in Fig.~\ref{fig:spectrum}.
(d) Peak battery population $P_B^{\max}$ for
separated contacts (white contours).
(e) Corresponding dynamics at $g=0.3J$ for
$\delta=0$ (gray), $2.5$ (blue), and $3.5$ (red).
(f) $P_B^{\max}$ at $g=0.3J$ for separated
(orange circles), braided (red squares), and
nested (blue triangles) contacts.
The dashed line marks the upper band edge
($\delta=2$).
In (d) and (f), the observation window is
progressively extended from $0\leq Jt\leq300$
to check the convergence of $P_B^{\max}$,
with upper limits of $Jt=1600$ and $1400$,
respectively.}
\label{fig:detuning}
\end{figure*}

At $g=4J$ and $\delta=0$, all six geometries in
Fig.~\ref{fig:spectrum} support four BOCs, two below
and two above the propagating band.
Retaining these four poles in Eq.~(\ref{eq:poleexp})
gives the reconstructed battery population
\begin{equation}
P_B^{\rm BOC}(t)=
\left|\sum_{n=1}^{4}R_n\e^{-\ii E_nt}\right|^2.
\label{eq:boc_population}
\end{equation}
For all six geometries, the maximum absolute deviation
from the full dynamics is below $0.015$ over
$2\leq Jt\leq20$, indicating that interference among
the four BOCs dominates charging after the initial
transient. Since the extended geometries exhibit
qualitatively similar oscillations,
Fig.~\ref{fig:strongdyn} shows only the three compact
geometries.

The rapid oscillations and slower envelopes in
Fig.~\ref{fig:strongdyn} originate from the different
energy splittings between the BOCs in
Figs.~\ref{fig:spectrum}(a)--\ref{fig:spectrum}(c).
Each pair contributes a cross term
$2\operatorname{Re}[R_nR_m^*
\e^{-\ii(E_n-E_m)t}]$ to Eq.~(\ref{eq:boc_population}),
with period $T_{nm}=2\pi/|E_n-E_m|$.
BOCs on opposite sides of the band have energy
differences of approximately $10J$--$13J$, producing
rapid oscillations with $JT_{nm}\simeq0.48$--$0.63$
in all three geometries.
The smaller energy splittings within each gap
determine the slower modulation scales.

For separated contacts [Fig.~\ref{fig:spectrum}(a)],
the lower- and upper-gap splittings of $0.534J$ and
$0.440J$ yield modulation periods of $JT\simeq11.77$
and $14.26$, respectively, accounting for the broad
envelopes in Fig.~\ref{fig:strongdyn}(a).
For braided contacts [Fig.~\ref{fig:spectrum}(b)],
the BOC spectrum is symmetric about the band center.
Both intragap splittings equal $1.478J$, giving a
common modulation period of $JT\simeq4.25$ that
accounts for the regularly spaced envelopes in
Fig.~\ref{fig:strongdyn}(b).
For nested contacts [Fig.~\ref{fig:spectrum}(c)],
the nearly equal splittings of $1.129J$ and $1.112J$
yield periods of $JT\simeq5.57$ and $5.65$,
consistent with the envelope spacing in
Fig.~\ref{fig:strongdyn}(c).

Within $0\leq Jt\leq20$, the full dynamics in
Figs.~\ref{fig:strongdyn}(a)--\ref{fig:strongdyn}(c)
yield peak populations of $0.926$, $0.940$, and $0.766$
at $Jt\simeq6.55$, $19.04$, and $2.74$, respectively.
The corresponding bare local ergotropies are
$W_B/\Omega_B\simeq0.852$, $0.881$, and $0.531$
[Eq.~(\ref{eq:ergotropy})].

The lower peak in the compact nested geometry follows
from the distribution of the transfer residues.
Using Eq.~(\ref{eq:overlap}) and the triangle
inequality underlying Eq.~(\ref{eq:bound}), we obtain
\begin{equation*}
P_B^{\rm BOC}(t)
\leq\left(\sum_{n=1}^{4}|R_n|\right)^2
=\left(\sum_{n=1}^{4}
\sqrt{Z_{A,n}Z_{B,n}}\right)^2.
\end{equation*}
The resulting upper bounds are $0.949$, $0.946$,
and $0.767$ for separated, braided, and nested
contacts, respectively.
In the nested geometry, the four BOCs together carry
more than $96\%$ of the spectral weight of each atom.
However, the atomic weights of individual BOCs are
less evenly distributed between the charger and the
battery, reducing the transfer bound to $0.767$,
close to the observed peak of $0.766$.
Thus, the BOC energy differences govern the
oscillation time scales, while the transfer residues
constrain the attainable charging amplitude.

\subsection{Detuning control of bound states and charging dynamics}

At bare resonance, charging at weak coupling is limited
in the separated and nested geometries
[Fig.~\ref{fig:weakdyn}].
We therefore examine whether common detuning can
enhance excitation transfer without requiring strong
coupling. We focus on the extended geometries, whose
additional interference conditions allow detuning
to access a wider range of spectral features.

Common detuning shifts the dressed levels relative
to the radiation zeros fixed by the contact geometry
[Figs.~\ref{fig:detuning}(a)--\ref{fig:detuning}(c)].
For a dark vector satisfying
$K(k_D)u_D=\chi_Du_D$, setting $\mu_D=0$ in
Eq.~(\ref{eq:mismatch}) gives the BIC detuning
\begin{equation}
\delta_{\BIC}=\frac{E_D-\omega_C}{J}
-\left(\frac{g}{J}\right)^2\chi_D.
\label{eq:detuningBIC}
\end{equation}
The contribution of a BIC to charging depends on
its transfer residue.
For separated contacts [Fig.~\ref{fig:detuning}(a)],
the BIC at $\delta\simeq-0.528$ has
$|R|\simeq0.400$, whereas the two degenerate BICs
at $\delta=\sqrt{2}$ have a vanishing combined
transfer residue.
For nested contacts [Fig.~\ref{fig:detuning}(c)],
the BIC at $\delta=\sqrt{2}$ has no overlap with
the initially excited charger.
Thus, tuning a dressed level to a radiation zero
can produce a BIC without enabling excitation
transfer through that state.

Within the band, the braided geometry exhibits a
pronounced enhancement of $P_B^{\max}$ near
$\delta=0.6$, substantially exceeding the values
for the other two geometries
[Fig.~\ref{fig:detuning}(f)].
As shown in Fig.~\ref{fig:detuning}(b), two dressed
branches cross the same radiation zero at
$\delta\simeq0.528$ and $0.708$.
Between these crossings, the two narrow resonances
have appreciable, nearly opposite transfer residues
and a splitting much larger than their linewidths.
They therefore mediate coherent exchange through
the same mechanism as the compact braided geometry
in Fig.~\ref{fig:weakdyn}(b).
At $\delta=0.6$, their splitting
$\Delta E\simeq0.147J$ gives $Jt^*\simeq21$
from Eq.~(\ref{eq:weaktime}), consistent with
the population peak of $0.667$ near that time.

Increasing the detuning also favors the formation
of upper-gap BOCs.
According to Table~\ref{tab:boc-thresholds},
at $g=0.3J$ all three geometries acquire two
upper-gap BOCs before the bare atomic frequency
reaches the upper band edge at $\delta=2$.
Figure~\ref{fig:detuning}(d) shows that tuning the
atomic frequency above the band can substantially
enhance charging even at weak coupling.

This enhancement comes at the cost of a longer
charging time.
For separated contacts [Fig.~\ref{fig:detuning}(e)],
increasing $\delta$ from $0$ to $2.5$ and $3.5$
raises the peak population from $0.20$ to $0.82$
and $0.95$, while delaying the peak from
$Jt\simeq8.2$ to $65.7$ and $169.7$, respectively.
Above the band, this trade-off follows from the
two upper-gap BOCs in Fig.~\ref{fig:detuning}(a).
As the atomic frequency moves farther above the
band, their transfer residues increase in magnitude,
allowing more complete excitation transfer, while
their decreasing energy splitting slows the coherent
exchange.
At large positive detuning, the peak populations
of the three geometries nearly coincide and approach
unity [Fig.~\ref{fig:detuning}(f)].
Common detuning thus enables nearly complete
excitation transfer at weak coupling with reduced
sensitivity of the peak population to the contact
geometry.

\section{Dissipation and experimental feasibility}
\label{sec:implementation}

The near-complete excitation transfer in
Fig.~\ref{fig:weakdyn}(b) relies on coherent
exchange between two narrow resonances.
We examine how parameter mismatches and
dissipation affect this mechanism and assess
the experimental requirements for observing
the first charging peak.

\emph{Coupling and frequency mismatches.}---%
For the compact braided geometry, we fix
$g=0.1J$ and $(\Omega_A+\Omega_B)/2=\omega_C$.
Changing only the second contact coupling of
atom $A$ to $g(1+\epsilon)$ and replacing $g^2$
in the sums of Eq.~(\ref{eq:DG}) by
$g_{ml}g_{m'l'}$ gives
\begin{equation}
\Delta_{AB}(\omega_C)=(1+\epsilon)\frac{g^2}{J},
\qquad
\Gamma_{AA}(\omega_C)=\epsilon^2\frac{g^2}{J}.
\label{eq:contact_imbalance}
\end{equation}
The imbalance modifies the coherent exchange
linearly, whereas the residual radiation rate
at the band center is quadratic in $\epsilon$.
For $\epsilon=0.05$, the peak over
$0\leq Jt\leq350$ shifts from $Jt=159.6$ to
$150.3$, while its height decreases only from
$0.9814$ to $0.9799$.

A frequency mismatch $\Delta\Omega=\Omega_A-\Omega_B$
reduces the mixing between the atomic excitations
and hence the transfer residues.
For equal contact couplings, the leading
weak-coupling Hamiltonian relative to $\omega_C$
is $(\Delta\Omega/2)\sigma_z+(g^2/J)\sigma_x$
in the atomic subspace.
Neglecting changes in photonic dressing and
radiative decay during the first exchange gives
$P_B^{\max}(\Delta\Omega)/P_B^{\max}(0)
\simeq[1+(J\Delta\Omega/2g^2)^2]^{-1}$.
At $\Delta\Omega=0.01J$, approximately half the
exchange splitting, both this estimate and the
full dynamics give $P_B^{\max}\simeq0.785$.

\emph{Relaxation and dephasing.}---%
For equal couplings and identical atomic frequencies
at bare resonance, we include independent
zero-temperature atomic relaxation and resonator
loss, together with Markovian pure dephasing,
through the master equation
\begin{align}
\dot{\rho}={}&-\ii[H,\rho]
+\gamma\sum_m\mathcal{D}[\sigma_m^-]\rho
\nonumber\\
&+\kappa\sum_j\mathcal{D}[C_j]\rho
+\frac{\gamma_\phi}{2}
\sum_m\mathcal{D}[\sigma_m^z]\rho,
\label{eq:master}
\end{align}
where $\mathcal{D}[O]\rho
=O\rho O^\dagger-\{O^\dagger O,\rho\}/2$.
The dynamics remains in the zero- and
single-excitation sectors.

For the predominantly atomic resonance doublet,
the additional population decay rate due to
relaxation and photon loss is approximately
$\Gamma_{\rm loss}\simeq
Z_D\gamma+(1-Z_D)\kappa$ to leading order,
where $Z_D$ approximates the atomic fraction
of either resonance.
Combining $Z_D=(1+g^2/J^2)^{-1}$ with
Eq.~(\ref{eq:weaktime}) yields
\begin{equation}
\Gamma_{\rm loss}t^*
\simeq\frac{\pi}{2}
\left(\frac{\gamma J}{g^2}+\frac{\kappa}{J}\right).
\label{eq:loss_timescale}
\end{equation}
Reducing $g$ suppresses radiative decay during
the first exchange as $(g/J)^4$
[Eq.~(\ref{eq:weaktime})] but increases the
accumulated effect of atomic relaxation as
$g^{-2}$ at fixed $J$ and $\gamma$.
Pure dephasing further reduces the coherence
required for excitation transfer.

\emph{Experimental considerations.}---%
Superconducting circuits have demonstrated coherent
exchange between braided giant atoms~\cite{Kannan2020},
interacting atom-photon bound states in resonator
arrays~\cite{Scigliuzzo2022}, and multisite coupling
of a transmon to a 44-cavity array~\cite{Structured2026}.
Taking $J/2\pi=249$ MHz from
Ref.~\cite{Scigliuzzo2022} as a reference scale,
the parameters of Fig.~\ref{fig:weakdyn}(b)
correspond to $g/2\pi\simeq25$ MHz per contact
and $t^*\simeq102$ ns.
The effective exchange coupling
$\Delta E/(4\pi)\simeq2.47$ MHz is comparable
to the $2$ MHz measured for braided giant atoms
in Ref.~\cite{Kannan2020}.

For an illustrative estimate, we use the
sweet-spot coherence times $T_1=871$ ns and
$T_2=1059$ ns and the fitted internal resonator
loss rate $\kappa/2\pi=590$ kHz reported in
Ref.~\cite{Structured2026}.
Setting $\gamma=1/T_1$ and
$\gamma_\phi=1/T_2-1/(2T_1)$, we solve
Eq.~(\ref{eq:master}) for the uniform array.
At the lossless peak time, resonator loss alone
gives $P_B\simeq0.978$, consistent with the small
photonic fraction $1-Z_D\simeq0.010$.
Including atomic relaxation reduces $P_B$ to
$0.871$, and adding pure dephasing gives
$P_B\simeq0.854$ and $W_B/\Omega_B\simeq0.708$
[Eq.~(\ref{eq:ergotropy})].
These estimates combine parameters from different
devices and assume that the quoted coherence
times apply at the operating frequency.

Resolving the radiative linewidth is more demanding
than observing the first charging peak.
At the same reference scale,
$\Gamma_{\rm pole}/2\pi\simeq240$ Hz corresponds
to a population lifetime of $0.66$ ms, far
exceeding the measured $T_1$.
Intrinsic relaxation can therefore mask the
radiative linewidth while still allowing
coherent transfer during the first exchange.

An implementation would require two transmons
with interleaved contact pairs and calibration
of the interference conditions using the measured
dispersion and coupling profile, particularly
in the presence of longer-range hopping or
lattice dimerization.
For centrally located contacts, delaying the
fastest boundary return beyond the first peak
requires an open chain of order
$2Jt^*\simeq320$ sites.
In shorter arrays, impedance-matched terminations
can suppress the influence of boundary
reflections~\cite{Ferreira2021}.
The strong-coupling regime $g=4J$ additionally
requires assessing disorder and loss relative
to the bandwidth and the validity of the
rotating-wave and two-level approximations.

\section{Conclusions}
\label{sec:Conclusions}

Using the projected atomic Green function, we have
investigated the charging performance of a
two-giant-atom quantum battery coupled to a
finite-band waveguide in both the weak- and
strong-coupling regimes.
The pole energies and linewidths determine the
oscillation and decay time scales, while the
off-diagonal residues quantify the contribution
of each pole to excitation transfer.

At weak coupling and bare resonance, the compact
braided geometry supports two narrow resonances
on opposite sides of the band-center radiation zero.
Their energy splitting scales as $g^2/J$, whereas
their radiative linewidth scales as $g^6/J^5$.
The resulting ratio $\Gamma/\Delta E\propto(g/J)^4$,
together with the large, nearly opposite transfer
residues, enables nearly complete excitation transfer
before appreciable radiative decay.
The long-lived oscillations originate from this
finite-lifetime resonance doublet rather than
from exact BICs.

In an infinite, lossless waveguide, the transfer
residues of BICs and BOCs determine the long-time
battery population.
A bound eigenspace can have a vanishing transfer
residue even when both atoms carry finite weight
in that subspace.
If only one bound energy contributes, the
asymptotic battery population cannot exceed $1/4$,
and the bare local ergotropy vanishes.
Interference between distinct bound energies can
sustain population oscillations.
At strong coupling, the coherent superposition
of four BOC amplitudes accurately reproduces the
charging dynamics of all six geometries studied
here after the initial transient over the time
interval examined.

We have also derived geometry-dependent thresholds
for BOC formation and examined how common detuning
controls charging.
Within the band, suitable detuning enhances
excitation transfer through a pair of narrow
resonances in the extended braided geometry.
Above the band, increasing detuning enables
nearly complete excitation transfer at weak
coupling and reduces the sensitivity of the peak
population to geometry. The decreasing energy
splitting between the dominant BOCs, however,
delays the charging peak.

These results provide a unified spectral description
of charging in the single-excitation regime,
relating the attainable battery population,
charging time, and persistence of excitation
transfer to the residues, energy splittings,
and lifetimes of the participating modes.

\begin{acknowledgments}
Y.-J. Song was supported by the National Natural Science Foundation of China (Grant No. 12205088), the Natural Science Foundation of Hunan Province (Grants No. 2026JJ50350 and No. 2025JJ50005), and the Open Research Fund of the Key Laboratory of Low Dimensional Quantum Structures and Quantum Control of Ministry of Education, Hunan Normal University (Grant No. QSQC2602). W. J. L. was supported by the National Natural Science Foundation of China (Grants No. 12205092 and No. 12381240349), the Hunan Provincial Natural Science Foundation of China (Grant No. 2023JJ40208), and the Open fund project of the Key Laboratory of Optoelectronic Control and Detection Technology of University of Hunan Province (Grant No. 2022HSKFJJ038).
\end{acknowledgments}

\makeatletter
\if@filesw\immediate\write\@auxout{\string\citation{QBArticleTitles}}\fi
\makeatother
\bibliographystyle{apsrev4-2}
\bibliography{refs}

@article{Allahverdyan2004,
  author  = {Allahverdyan, A. E. and Balian, R. and Nieuwenhuizen, {\relax Th}. M.},
  title   = {Maximal work extraction from finite quantum systems},
  journal = {Europhys. Lett.},
  volume  = {67},
  number  = {4},
  pages   = {565--571},
  year    = {2004},
  doi     = {10.1209/epl/i2004-10101-2}
}

@article{Binder2015,
  title={Quantacell: Powerful charging of quantum batteries},
  author={Binder, Felix C. and Vinjanampathy, Sai and Modi, Kavan and Goold, John},
  journal={New J. Phys.},
  volume={17},
  number = {7},
  pages={075015},
  year={2015},
  doi = {10.1088/1367-2630/17/7/075015}
}

@article{Campaioli2024,
  author  = {Campaioli, Francesco and Gherardini, Stefano and Quach, James Q. and Polini, Marco and Andolina, Gian Marcello},
  title   = {Colloquium: Quantum batteries},
  journal = {Rev. Mod. Phys.},
  volume  = {96},
  number = {3},
  pages   = {031001},
  year    = {2024},
  doi     = {10.1103/RevModPhys.96.031001}
}

@article{Song2024,
  author  = {Song, Wan-Lu and Liu, Hai-Bin and Zhou, Bin and Yang, Wan-Li and An, Jun-Hong},
  title   = {Remote charging and degradation suppression for the quantum battery},
  journal = {Phys. Rev. Lett.},
  volume  = {132},
  number = {9},
  pages   = {090401},
  year    = {2024},
  doi     = {10.1103/PhysRevLett.132.090401}
}

@article{Sheremet2023,
  author  = {Sheremet, Alexandra S. and Petrov, Mihail I. and Iorsh, Ivan V. and Poshakinskiy, Alexander V. and Poddubny, Alexander N.},
  title   = {Waveguide quantum electrodynamics: Collective radiance and photon-photon correlations},
  journal = {Rev. Mod. Phys.},
  volume  = {95},
  number = {1},
  pages   = {015002},
  year    = {2023},
  doi     = {10.1103/RevModPhys.95.015002}
}

@article{GonzalezTudela2024,
  author  = {Gonz{\'a}lez-Tudela, Alejandro and Reiserer, Andreas and Garc{\'i}a-Ripoll, Juan Jos{\'e} and Garc{\'i}a-Vidal, Francisco J.},
  title   = {Light--matter interactions in quantum nanophotonic devices},
  journal = {Nat. Rev. Phys.},
  volume  = {6},
  number = {3},
  pages   = {166--179},
  year    = {2024},
  doi     = {10.1038/s42254-023-00681-1}
}

@article{Kockum2014,
 title={Designing frequency-dependent relaxation rates and {Lamb} shifts for a giant artificial atom},
 author={Kockum, Anton Frisk and Delsing, Per and Johansson, Göran},
 journal={Phys. Rev. A},
 volume={90},
 number = {1},
 pages={013837},
 year={2014},
 doi= {10.1103/PhysRevA.90.013837}
}

@article{Kannan2020,
title={Waveguide quantum electrodynamics with superconducting artificial giant atoms},
fullauthor = {Kannan, Bharath and Ruckriegel, Max J. and Campbell, Daniel L. and Kockum, Anton Frisk and Braumüller, Jochen and Kim, David K. and Kjaergaard, Morten and Krantz, Philip and Melville, Alexander and Niedzielski, Bethany M. and Vepsäläinen, Antti and Winik, Roni and Yoder, Jonilyn L. and Nori, Franco and Orlando, Terry P. and Gustavsson, Simon and Oliver, William D.},
author={Kannan, Bharath and others},
journal={Nature (London)},
volume={583},
number = {7818},
pages={775--779},
year={2020},
doi= {10.1038/s41586-020-2529-9}
}

@article{Kockum2018,
  author  = {Kockum, Anton Frisk and Johansson, G{\"o}ran and Nori, Franco},
  title   = {Decoherence-free interaction between giant atoms in waveguide quantum electrodynamics},
  journal = {Phys. Rev. Lett.},
  volume  = {120},
  number = {14},
  pages   = {140404},
  year    = {2018},
  doi     = {10.1103/PhysRevLett.120.140404}
}

@article{Zhou2008,
  author  = {Zhou, Lan and Gong, Z. R. and Liu, Yu-xi and Sun, C. P. and Nori, Franco},
  title   = {Controllable scattering of a single photon inside a one-dimensional resonator waveguide},
  journal = {Phys. Rev. Lett.},
  volume  = {101},
  number = {10},
  pages   = {100501},
  year    = {2008},
  doi     = {10.1103/PhysRevLett.101.100501}
}

@article{JohnWang1990,
title={Quantum electrodynamics near a photonic band gap: Photon bound states and dressed atoms},
author={John, Sajeev and Wang, Jian},
journal={Phys. Rev. Lett.},
volume={64},
number = {20},
pages={2418--2421},
year={1990},
doi = {10.1103/PhysRevLett.64.2418}
}

@article{Calajo2016,
  author  = {Calaj{\'o}, Giuseppe and Ciccarello, Francesco and Chang, Darrick and Rabl, Peter},
  title   = {Atom-field dressed states in slow-light waveguide {QED}},
  journal = {Phys. Rev. A},
  volume  = {93},
  number = {3},
  pages   = {033833},
  year    = {2016},
  doi     = {10.1103/PhysRevA.93.033833}
}

@article{Friedrich1985,
title={Interfering resonances and bound states in the continuum},
author={Friedrich, H. and Wintgen, D.},
journal={Phys. Rev. A},
volume={32},
number = {6},
pages={3231--3242},
year={1985},
doi = {10.1103/PhysRevA.32.3231}
}

@article{Hsu2016,
  author = {Hsu, Chia Wei and Zhen, Bo and Stone, A. Douglas and Joannopoulos, John D. and Solja{\v c}i{\'c}, Marin},
  title = {Bound states in the continuum},
  journal = {Nat. Rev. Mater.},
  volume = {1},
  number = {9},
  pages = {16048},
  year = {2016},
  doi = {10.1038/natrevmats.2016.48}
}

@article{Zhang2023CRW,
  author  = {Zhang, Xiaojun and Liu, Chengge and Gong, Zhirui and Wang, Zhihai},
  title   = {Quantum interference and controllable magic cavity {QED} via a giant atom in a coupled resonator waveguide},
  journal = {Phys. Rev. A},
  volume  = {108},
  number = {1},
  pages   = {013704},
  year    = {2023},
  doi     = {10.1103/PhysRevA.108.013704}
}

@article{ZhaoWang2020,
  author  = {Wei Zhao and Zhihai Wang},
  title   = {Single-photon scattering and bound states in an
             atom-waveguide system with two or multiple coupling points},
  journal = {Phys. Rev. A},
  volume  = {101},
  number = {5},
  pages   = {053855},
  year    = {2020},
  doi = {10.1103/PhysRevA.101.053855}
}

@article{Yu2025BIC,
  author  = {Yu, Hongwei and Zhang, Xiaojun and Wang, Zhihai and Wang, Jin},
  title   = {Rabi oscillation and fractional population via the bound states in the continuum in a giant-atom waveguide {QED} setup},
  journal = {Phys. Rev. A},
  volume  = {111},
  number = {5},
  pages   = {053710},
  year    = {2025},
  doi     = {10.1103/PhysRevA.111.053710}
}

@article{Lu2026OBS,
  author  = {L{\"u}, F. J. and Jia, W. Z.},
  title   = {Oscillating bound states in a waveguide-{QED} system with two giant atoms},
  journal = {Phys. Rev. A},
  volume  = {113},
  number = {5},
  pages   = {053703},
  year    = {2026},
  doi     = {10.1103/p67j-1r3b}
}

@article{GuoOscillating2020,
  author  = {Guo, Lingzhen and Kockum, Anton Frisk and Marquardt, Florian and Johansson, G{\"o}ran},
  title   = {Oscillating bound states for a giant atom},
  journal = {Phys. Rev. Res.},
  volume  = {2},
  number = {4},
  pages   = {043014},
  year    = {2020},
  doi     = {10.1103/PhysRevResearch.2.043014}
}

@article{JiaYu2024,
  author  = {Jia, W. Z. and Yu, M. T.},
  title   = {Atom-photon dressed states in a waveguide-{QED} system with multiple giant atoms},
  journal = {Opt. Express},
  volume  = {32},
  number  = {6},
  pages   = {9495--9511},
  year    = {2024},
  doi     = {10.1364/OE.518325}
}

@article{Soro2023,
  author  = {Soro, Ariadna and S{\'a}nchez Mu{\~n}oz, Carlos and Kockum, Anton Frisk},
  title   = {Interaction between giant atoms in a one-dimensional structured environment},
  journal = {Phys. Rev. A},
  volume  = {107},
  number = {1},
  pages   = {013710},
  year    = {2023},
  doi     = {10.1103/PhysRevA.107.013710}
}

@article{WuAn2026,
  author  = {Wu, Zong-Wei and An, Jun-Hong},
  title   = {Strongly coupled giant-atom waveguide quantum electrodynamics},
  journal = {Phys. Rev. A},
  volume  = {113},
  number = {5},
  pages   = {053724},
  year    = {2026},
  doi     = {10.1103/l1fq-gbbl}
}

@article{Yan2026,
  author  = {Yan, Ke-Xiong and Liu, Yang and Xiao, Yang and Lin, Jun-Hao and Song, Jie and Chen, Ye-Hong and Nori, Franco and Xia, Yan},
  title   = {Giant-atom quantum batteries: Lossless energy transfer via interference engineering},
  journal = {Phys. Rev. Lett.},
  volume  = {136},
  number  = {18},
  pages   = {180401},
  year    = {2026},
  doi     = {10.1103/43n6-rnj3}
}

@article{QiaoZhao2026,
  title = {Giant-atom quantum battery},
  author = {Qiao, Lei and Zhao, P. Z.},
  journal = {Phys. Rev. A},
  volume = {114},
  number = {2},
  pages = {022205},
  numpages = {10},
  year = {2026},
  month = {Aug},
  publisher = {American Physical Society},
  doi = {10.1103/w4k2-jytw},
  url = {https://link.aps.org/doi/10.1103/w4k2-jytw}
}

@book{Economou2006,
  author    = {Eleftherios N. Economou},
  title     = {Green's Functions in Quantum Physics},
  edition   = {3},
  publisher = {Springer},
  address   = {Berlin, Heidelberg},
  year      = {2006},
  doi       = {10.1007/3-540-28841-4}
}

@book{CohenTannoudji1992,
  author    = {Claude Cohen-Tannoudji and Jacques Dupont-Roc and Gilbert Grynberg},
  title     = {Atom-Photon Interactions: Basic Processes and Applications},
  publisher = {Wiley},
  address   = {New York},
  year      = {1992},
  isbn      = {0471625566}
}

@article{Scigliuzzo2022,
  author  = {Scigliuzzo, M. and Calaj{\`o}, G. and Ciccarello, F. and Perez Lozano, D. and Bengtsson, A. and Scarlino, P. and Wallraff, A. and Chang, D. and Delsing, P. and Gasparinetti, S.},
  title   = {Controlling atom-photon bound states in an array of {Josephson}-junction resonators},
  journal = {Phys. Rev. X},
  volume  = {12},
  number  = {3},
  pages   = {031036},
  year    = {2022},
  doi     = {10.1103/PhysRevX.12.031036}
}

@CONTROL{QBArticleTitles, title = "0"}

@article{GuoArray2026,
  author = {Guo, Xiang and Zhang, Xiaojun and Weng, Mingzhu and Bin, Qian and Liu, Hao-di and Xing, Hai-Jun and L{\"u}, Xin-You and Wang, Zhihai},
  title = {Bound state in the continuum and multiple atom state transfer applications in a waveguide {QED} setup},
  journal = {Phys. Rev. Lett.},
  volume = {137},
  number = {7},
  pages = {073601},
  year = {2026},
  doi = {10.1103/y1rg-p9hx}
}

@article{Legon2026,
  author = {Leg{\'o}n, Alexis R. and Rojas, Mario Miranda and Orellana, Pedro and Norambuena, Ariel},
  title = {Geometric control of maximal entanglement via bound states in the continuum},
  journal = {Sci. Rep.},
  year = {2026},
  note = {advance online publication},
  doi = {10.1038/s41598-026-80774-w}
}

@article{Structured2026,
  fullauthor = {Jouanny, Vincent and Peyruchat, L{\'e}o and Scigliuzzo, Marco and Mercurio, Alberto and Di Benedetto, Enrico and De Bernardis, Daniele and Sbroggi{\`o}, Davide and Frasca, Simone and Savona, Vincenzo and Ciccarello, Francesco and Scarlino, Pasquale},
  author = {Jouanny, Vincent and others},
  title = {Superstrong dynamics and directional emission of a giant atom in a structured bath},
  journal = {Nat. Phys.},
  year = {2026},
  note = {advance online publication},
  doi = {10.1038/s41567-026-03481-3}
}

@article{Gustafsson2014,
  author  = {Gustafsson, Martin V. and Aref, Thomas and Kockum, Anton Frisk and Ekstr{\"o}m, Maria K. and Johansson, G{\"o}ran and Delsing, Per},
  title   = {Propagating phonons coupled to an artificial atom},
  journal = {Science},
  volume  = {346},
  number = {6206},
  pages   = {207--211},
  year    = {2014},
  doi     = {10.1126/science.1257219}
}

@article{Campaioli2017,
  author  = {Campaioli, Francesco and Pollock, Felix A. and Binder, Felix C. and C{\'e}leri, Lucas and Goold, John and Vinjanampathy, Sai and Modi, Kavan},
  title   = {Enhancing the charging power of quantum batteries},
  journal = {Phys. Rev. Lett.},
  volume  = {118},
  number = {15},
  pages   = {150601},
  year    = {2017},
  doi     = {10.1103/PhysRevLett.118.150601}
}

@article{Caravelli2021,
  author  = {Caravelli, Francesco and Yan, Bin and Garc{\'i}a-Pintos, Luis Pedro and Hamma, Alioscia},
  title   = {Energy storage and coherence in closed and open quantum batteries},
  journal = {Quantum},
  volume  = {5},
  pages   = {505},
  year    = {2021},
  doi     = {10.22331/q-2021-07-15-505}
}

@article{Roy2017,
  author  = {Roy, Dibyendu and Wilson, C. M. and Firstenberg, Ofer},
  title   = {Colloquium: Strongly interacting photons in one-dimensional continuum},
  journal = {Rev. Mod. Phys.},
  volume  = {89},
  number = {2},
  pages   = {021001},
  year    = {2017},
  doi     = {10.1103/RevModPhys.89.021001}
}

@article{CaiJia2021,
  author  = {Cai, Q. Y. and Jia, W. Z.},
  title   = {Coherent single-photon scattering spectra for a giant-atom waveguide-{QED} system beyond the dipole approximation},
  journal = {Phys. Rev. A},
  volume  = {104},
  number = {3},
  pages   = {033710},
  year    = {2021},
  doi     = {10.1103/PhysRevA.104.033710}
}

@article{Guo2017,
  author  = {Guo, Lingzhen and Grimsmo, Arne and Kockum, Anton Frisk and Pletyukhov, Mikhail and Johansson, G{\"o}ran},
  title   = {Giant acoustic atom: A single quantum system with a deterministic time delay},
  journal = {Phys. Rev. A},
  volume  = {95},
  number = {5},
  pages   = {053821},
  year    = {2017},
  doi     = {10.1103/PhysRevA.95.053821}
}

@article{Andersson2019,
  author  = {Andersson, Gustav and Suri, Baladitya and Guo, Lingzhen and Aref, Thomas and Delsing, Per},
  title   = {Non-exponential decay of a giant artificial atom},
  journal = {Nat. Phys.},
  volume  = {15},
  number = {11},
  pages   = {1123--1127},
  year    = {2019},
  doi     = {10.1038/s41567-019-0605-6}
}

@article{GuoBIC2020,
  author  = {Guo, Shangjie and Wang, Yidan and Purdy, Thomas and Taylor, Jacob},
  title   = {Beyond spontaneous emission: Giant atom bounded in the continuum},
  journal = {Phys. Rev. A},
  volume  = {102},
  number = {3},
  pages   = {033706},
  year    = {2020},
  doi     = {10.1103/PhysRevA.102.033706}
}

@article{Wang2021,
  author  = {Wang, Xin and Liu, Tao and Kockum, Anton Frisk and Li, Hong-Rong and Nori, Franco},
  title   = {Tunable chiral bound states with giant atoms},
  journal = {Phys. Rev. Lett.},
  volume  = {126},
  number = {4},
  pages   = {043602},
  year    = {2021},
  doi     = {10.1103/PhysRevLett.126.043602}
}

@article{Xiao2022,
  author  = {Xiao, Han and Wang, Luojia and Li, Zheng-Hong and Chen, Xianfeng and Yuan, Luqi},
  title   = {Bound state in a giant atom-modulated resonators system},
  journal = {npj Quantum Inf.},
  volume  = {8},
  number = {1},
  pages   = {80},
  year    = {2022},
  doi     = {10.1038/s41534-022-00591-7}
}

@article{Wang2024,
  author  = {Wang, Xin and Zhu, Huai-Bing and Liu, Tao and Nori, Franco},
  title   = {Realizing quantum optics in structured environments with giant atoms},
  journal = {Phys. Rev. Res.},
  volume  = {6},
  number = {1},
  pages   = {013279},
  year    = {2024},
  doi     = {10.1103/PhysRevResearch.6.013279}
}

@article{Sundaresan2019,
  author  = {Sundaresan, N. M. and Lundgren, R. and Zhu, G. and Gorshkov, A. V. and Houck, A. A.},
  title   = {Interacting qubit-photon bound states with superconducting circuits},
  journal = {Phys. Rev. X},
  volume  = {9},
  number  = {1},
  pages   = {011021},
  year    = {2019},
  doi     = {10.1103/PhysRevX.9.011021}
}

@article{QiaoSong2019,
  author  = {Qiao, Lei and Song, Ya-Ju and Sun, Chang-Pu},
  title   = {Quantum phase transition and interference trapping of populations in a coupled-resonator waveguide},
  journal = {Phys. Rev. A},
  volume  = {100},
  number  = {1},
  pages   = {013825},
  year    = {2019},
  doi     = {10.1103/PhysRevA.100.013825}
}

@article{SongQiao2020,
  author  = {Song, Ya-Ju and Qiao, Lei},
  title   = {Controlling single-photon scattering in a rectangular waveguide by a {V}-type three-level emitter},
  journal = {Opt. Express},
  volume  = {28},
  number  = {25},
  pages   = {37639--37653},
  year    = {2020},
  doi     = {10.1364/OE.404467}
}

@article{LiuSong2026,
  author  = {Liu, Yan and Xiang, Qing-Ao and Yang, Xin-Yuan and Yuan, Ji-Bing and Tang, Shi-Qing and Wang, Xin-Wen and Song, Ya-Ju},
  title   = {On-demand control of input-state-dependent single-photon scattering in multi-mode waveguides},
  journal = {Opt. Express},
  volume  = {34},
  number  = {5},
  pages   = {8208--8222},
  year    = {2026},
  doi     = {10.1364/OE.587596}
}

@article{Ferreira2021,
  author = {Ferreira, Vinicius S. and Banker, Jash and Sipahigil, Alp and Matheny, Matthew H. and Keller, Andrew J. and Kim, Eunjong and Mirhosseini, Mohammad and Painter, Oskar},
  title = {Collapse and Revival of an Artificial Atom Coupled to a Structured Photonic Reservoir},
  journal = {Phys. Rev. X},
  volume = {11},
  pages = {041043},
  year = {2021},
  doi = {10.1103/PhysRevX.11.041043}
}

\end{document}